\documentclass{webofc}

\usepackage[varg]{txfonts}   
\usepackage{hyperref}
\usepackage{url}
\usepackage{xcolor}

\hypersetup{colorlinks=true,citecolor=blue,urlcolor=blue,linkcolor=blue}
\begin{document}
\title{A Multi-Detector Gammapy Framework for Neutrino Source Searches}
%
%

\author{
B. Baret\inst{1}
\and
A. Condorelli\inst{1}\thanks{\email{condorelli@apc.in2p3.fr}}
\and
S. El Hedri\inst{1}
\and
B. Khelifi\inst{1}
\and
R. Terrier\inst{1}
}

\institute{
Université Paris Cité, CNRS, Astroparticule et Cosmologie, F-75013 Paris, France
}

\abstract{
{We implement the public KM3NeT/ARCA instrument response functions in Gammapy and compare likelihood-ratio pseudo-experiments with the computationally efficient Cash--Asimov approximation for estimating the discovery flux of point-like sources across declinations. We discuss the accuracy and limitations of the approximation for preliminary source screening, paving the way for joint gamma-ray/neutrino analyses. Under the adopted, different threshold conventions, Cash--Asimov yields flux estimates up to approximately 15\% lower than pseudo-experiments.}}

\maketitle
\section{Introduction}

The identification of the sources responsible for the observed astrophysical neutrino flux remains one of the major challenges of multi-messenger astronomy. Despite the detection of a diffuse high-energy neutrino flux by IceCube~{\cite{IceCube2013}} and the recent observation of the ultra-high-energy event KM3-230213A by KM3NeT~{\cite{KM3NeT2025}}, only a handful of candidate neutrino sources have been identified so far.

Gamma-ray observations provide an efficient way to reduce this search space. Since gamma rays and neutrinos can both originate from hadronic interactions, gamma-ray catalogues naturally define promising targets for neutrino searches. Exploiting this complementarity requires a common analysis framework capable of handling observations from different experiments while accounting for their respective detector responses.

Gammapy has become the reference open-source framework for high-energy gamma-ray astronomy, providing standardized tools for data reduction, instrument response functions (IRFs), source modelling and likelihood analyses~\cite{Gammapy}. Extending this framework to neutrino telescopes enables homogeneous analyses across different observatories and naturally opens the way to future joint gamma-ray/neutrino studies~\cite{Unbehaun2024}.
{Here we implement KM3NeT/ARCA point-source analyses within this framework and assess the Cash--Asimov approximation against likelihood-ratio pseudo-experiments, motivated by the computational cost of dedicated analyses of large source catalogues.}

\section{KM3NeT instrument response functions}

\begin{figure}[t]
\centering
\sidecaption
\includegraphics[width=0.70\linewidth]{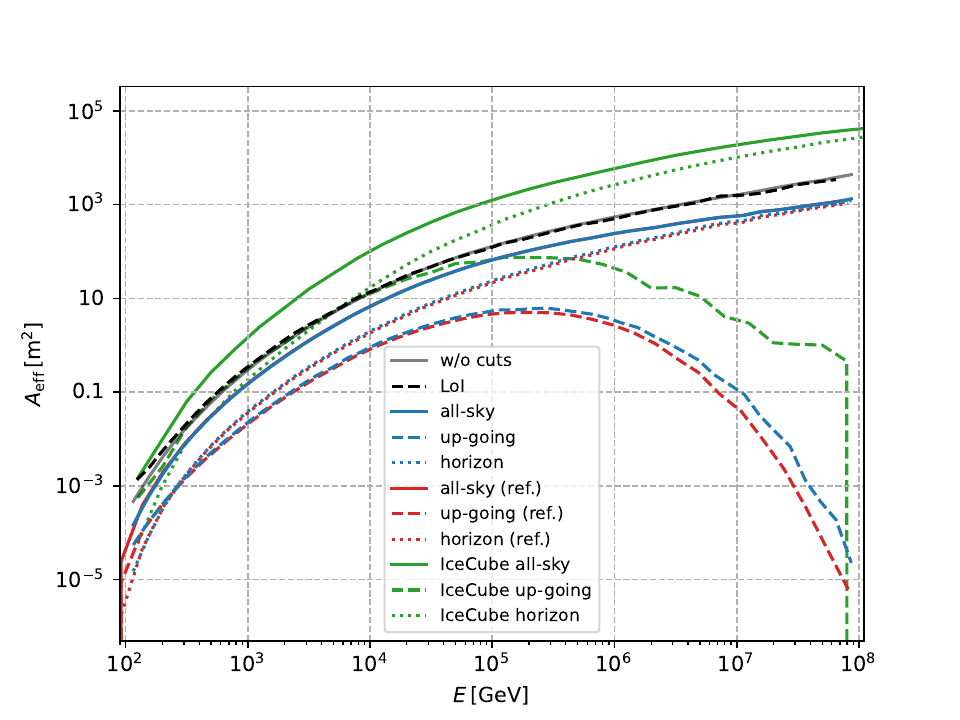}
\caption{
{Effective areas for KM3NeT/ARCA and IceCube~\cite{IceCubeIRFs}, compared with the KM3NeT Letter of Intent~\cite{KM3NeTLoI}. The KM3NeT curves, including the reference (``ref.'') and no-analysis-cuts (``w/o cuts'') configurations, are taken from the joint CTA--KM3NeT study with the Erlangen CTA group~\cite{Unbehaun2024}.}
}

\label{fig:irf}
\end{figure}

The analysis framework relies on public Instrument Response Functions (IRFs) describing the detector response to astrophysical neutrinos. As in gamma-ray astronomy, the detector response is factorized into a set of independent quantities that characterize the efficiency, angular resolution, energy reconstruction and residual background. 
{The KM3NeT IRFs adopted here are taken from Ref.~\cite{Unbehaun2024}.}

The effective area represents the equivalent detector surface that would produce the observed event rate for a given neutrino flux. Owing to neutrino absorption inside the Earth and the energy-dependent detector acceptance, the effective area strongly depends on both neutrino energy and arrival direction. Figure~\ref{fig:irf} illustrates the effective areas currently available for KM3NeT together with the corresponding IceCube public IRFs.

The angular response of the detector is described through the point spread function, which gives the probability distribution of the reconstructed direction with respect to the true neutrino direction. Together with the energy dispersion matrix, relating true and reconstructed neutrino energies, these quantities define the expected signal distribution in the likelihood analysis. The background model accounts for the residual atmospheric muons and atmospheric neutrinos surviving the event selection. 
{The Gamma Astro Data Format (GADF) allows these responses to be integrated into Gammapy and treated within the same software environment as gamma-ray observations.}

\section{Analysis framework}

{Observations are represented by \texttt{MapDataset} objects combining exposure, detector response and background. For point-like sources, the expected signal counts are obtained by convolving the assumed neutrino flux with the IRFs in reconstructed energy and spatial bins.}

\begin{figure}[t]
\sidecaption
\centering
\includegraphics[width=0.7\linewidth]{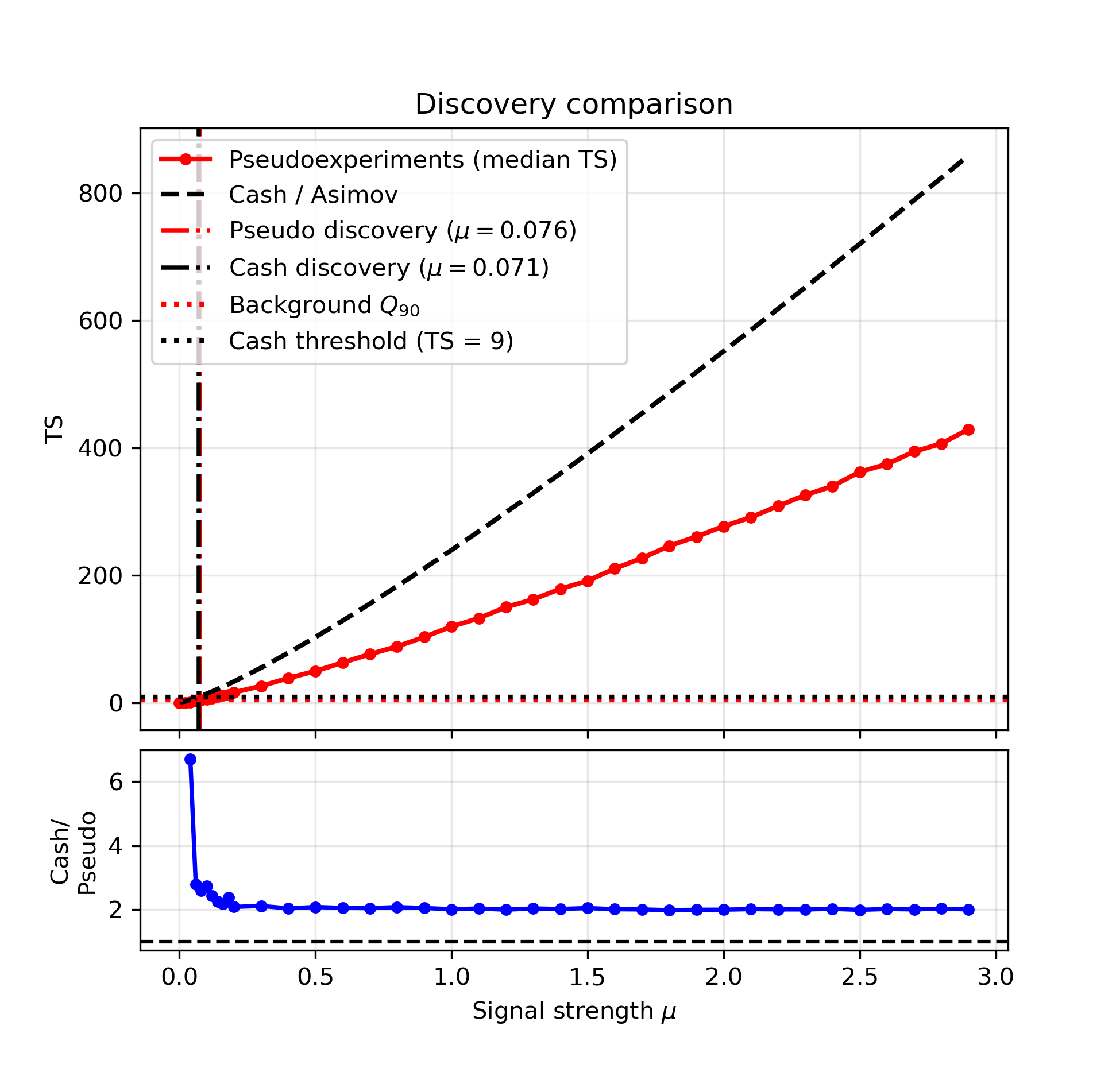}
\caption{
{Comparison of the test statistic as a function of signal strength for likelihood-ratio pseudo-experiments and the Cash--Asimov approximation. Background Q90 denotes the null 90th percentile; the Cash threshold is $TS=9$. Vertical lines indicate the median pseudo-experiment crossing and the Asimov threshold crossing, respectively.} }

\label{fig:cash}
\end{figure}

{
The signal strength $\mu$ scales the reference differential flux, $\Phi(E)=\mu\Phi_{\rm ref}(E)$. We adopt a 10-year livetime and the $E^{-2}$ benchmark spectrum, reference flux and event selections of Ref.~\cite{KM3NeTAstronomy}. Expected counts are $\lambda_i=b_i+\mu s_i$, with signal and background templates fixed by the adopted selections. Only the signal normalization is fitted. We generate $10^4$ background-only and $2\times10^3$ signal-plus-background pseudo-experiments per injected signal strength.

The pseudo-experiment statistic is $q=\ln\mathcal{L}(\hat\mu)-\ln\mathcal{L}(0)$, whereas the Cash statistic uses $TS=C(0)-C(\hat\mu)=2q$ for identical data and hypotheses. This convention explains the factor of two at large signal strength in Fig.~\ref{fig:cash}, shown for $\delta=0^\circ$.

For pseudo-experiments, the discovery strength is defined by $P_{\mu_{\rm disc}}(q>Q_{90})=0.5$, where $Q_{90}$ is the 90th percentile of the background-only distribution. For Cash--Asimov, we require $Z_A=\sqrt{TS_A}=3$, corresponding to an approximate median local significance of $3\sigma$~\cite{Cowan2011}. These criteria have different nominal false-positive probabilities (0.1 and 0.00135, respectively), and thus do not constitute a matched-significance comparison.

}

\section{Results}
\begin{figure}[t]
\sidecaption
\centering
\includegraphics[width=0.7\linewidth]{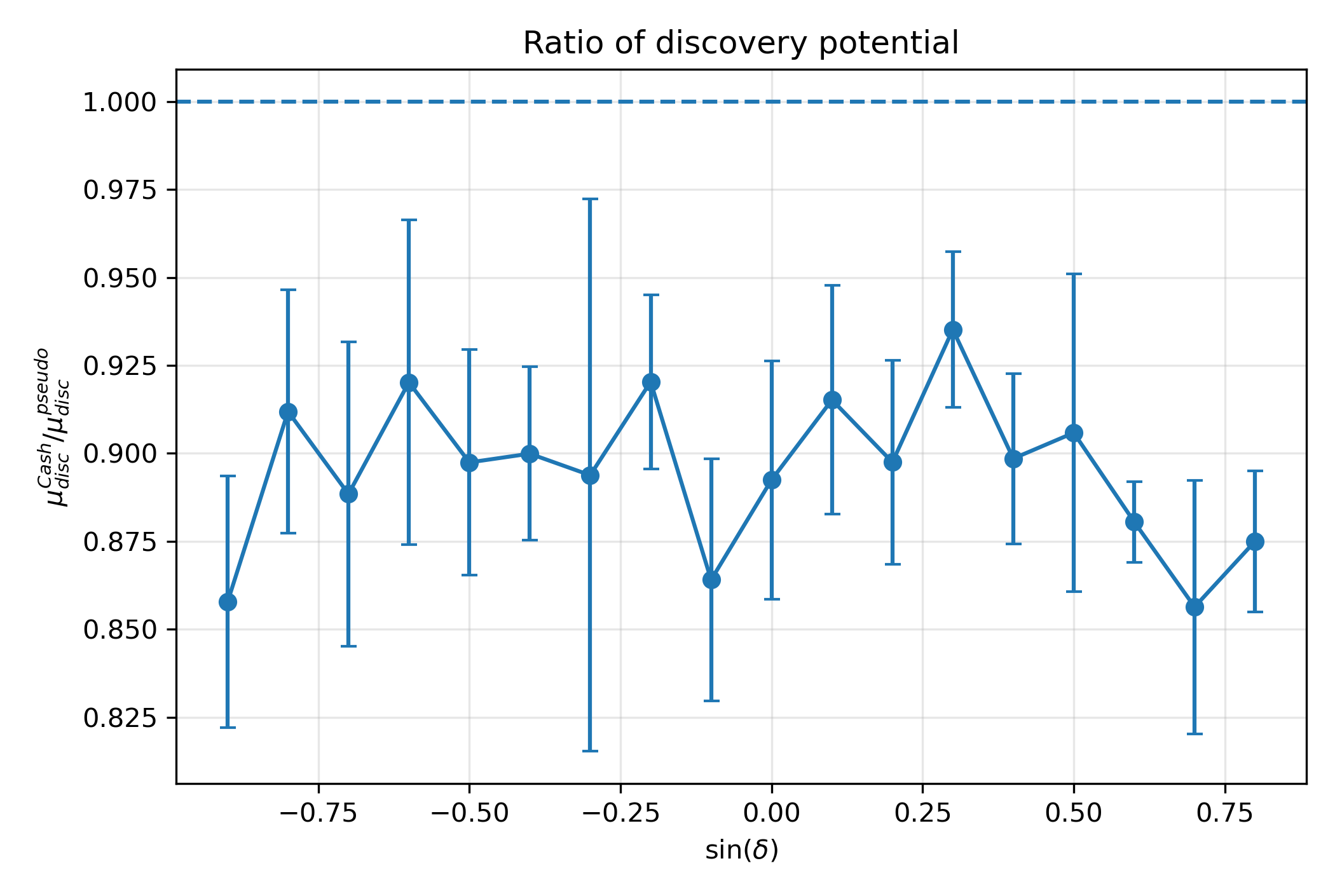}
\caption{
{Ratio of the discovery flux estimates obtained with the Cash--Asimov approximation and likelihood-ratio pseudo-experiments as a function of source declination. Values below unity indicate a smaller flux estimate from Cash--Asimov. Error bars propagate the finite-sample uncertainty of the background-only TS quantile through the local slope of the median TS curve to the flux ratio.}}
\label{fig:mapdataset}
\end{figure}
The comparison between the two statistical approaches was performed over the full declination range currently covered by the public KM3NeT IRFs. For each source position, the discovery potential obtained from Cash--Asimov was compared with the corresponding value derived from likelihood-ratio pseudo-experiments. Figure~\ref{fig:mapdataset} summarizes the ratio between the two estimators.
{The Cash--Asimov estimates are systematically lower, with ratios of approximately 0.85--0.94. Since the adopted thresholds correspond to different nominal false-positive probabilities, this difference cannot be interpreted solely as a bias of the Asimov approximation. A comparison at matched significance and statistical power would be needed to isolate the effect of the approximation itself.}

While pseudo-experiments require the generation of thousands of Monte Carlo realizations for each source, the Cash--Asimov approach provides a deterministic estimate of the discovery potential.
{This computational advantage is particularly relevant when scanning large catalogues over a range of source positions. The approximation can be used to obtain preliminary flux estimates, with dedicated pseudo-experiments subsequently employed to calibrate the discovery threshold and quantify the statistical power for selected targets.}

\section{{Conclusions}}
{The Gammapy implementation enables efficient KM3NeT point-source studies. Cash--Asimov estimates are useful for preliminary screening, while pseudo-experiments remain important for calibrating discovery thresholds and statistical power. The framework supports future multi-detector analyses.}

\section*{{Acknowledgements}}
The authors gratefully acknowledge funding from ACME project, funded by
the European Union’s Horizon Europe Research and innovation programme under Grant
Agreement No 101131928.

\end{document}